\documentclass{article}
\usepackage[preprint]{tmlr}
\usepackage{booktabs}
\usepackage{graphicx}
\usepackage{amsmath}
\usepackage{amssymb}
\usepackage{subcaption}
\usepackage{url}

\newcommand{\sysname}{ReplayKV}

\newcommand{\rulerSevenB}{95.38\%}
\newcommand{\rulerFourteenB}{98.46\%}
\newcommand{\rulerThirtyTwoB}{100.0\%}
\newcommand{\denseSevenB}{67.95\%}
\newcommand{\denseFourteenB}{73.77\%}
\newcommand{\denseThirtyTwoB}{84.49\%}
\newcommand{\rulerLlamaOurs}{95.38\%}
\newcommand{\rulerLlamaDense}{76.36\%}
\newcommand{\rulerOneM}{96.67\%}
\newcommand{\rulerTwoM}{95.0\%}
\newcommand{\rulerFourM}{100.0\%}
\newcommand{\rulerEightM}{100.0\%}
\newcommand{\flatGpuGB}{33.4}
\newcommand{\snapHalf}{19.1\%}
\newcommand{\snapNine}{9.7\%}
\newcommand{\streamHalf}{26.4\%}
\newcommand{\streamNine}{9.0\%}
\newcommand{\lbSparse}{42.05\%}   
\newcommand{\lbTags}{41.48\%}     
\newcommand{\lbEmbed}{38.64\%}    
\newcommand{\lbFull}{41.84\%}     

\title{\sysname: Bounded-Replay Long-Context Serving with a Self-Built Index}

\author{\name Kareem Fareed \email kfareed@stanford.edu \\
\addr Stanford University}

\begin{document}
\maketitle

\begin{abstract}
Long-context serving costs memory and compute proportional to context
length, although for most queries only a small, query-dependent fraction of
the context is relevant. We present \sysname, a serving architecture for
\emph{evidence-shaped} long-context workloads (retrieval, tracking,
aggregation, multi-hop question answering) in which the serving engine
indexes its own token stream: one CPU pass over the tokens it already
holds computes per-block lexical statistics and looks up semantic tags
from a 2.4\,MB table distilled offline from an embedding model, so no
neural network, vector store, or second model exists anywhere in the
serving path. At query time, typed operators select a bounded working set
of a few thousand tokens; the model attends only to those tokens, making
GPU memory independent of context length. These properties distinguish
the design from retrieval-augmented generation, against which we compare
directly. The claim is scoped to a better serving architecture for this
workload class, not general reasoning over arbitrary long contexts. On
the official RULER benchmark at 128K tokens, \sysname{} scores
\rulerSevenB{} with Qwen2.5-7B,
\rulerFourteenB{} with 14B, and \rulerThirtyTwoB{} with 32B, exceeding
dense full-context attention at every scale (by 15.5--27.4 points) and on
a held-out model family (Llama-3.1-8B: \rulerLlamaOurs{} vs.\
\rulerLlamaDense). From 1M to 8M tokens, quality remains between 95.0\%
and 100.0\% (n=5 per task) on a single A100 with peak memory constant at
\flatGpuGB\,GB, at context lengths where dense attention cannot run on
this hardware. Eviction baselines
(SnapKV, StreamingLLM) retaining $50\times$ more tokens score
\snapHalf--\streamHalf{} on the same data, and an embedding-retrieval
pipeline at matched replay budget trails on end-to-end tasks while
requiring roughly $100\times$ the index size and a second resident model.
\sysname{} is implemented as a vLLM plugin and as an engine-agnostic proxy
for local inference engines. All benchmarks use official data generators;
code, runners, frozen configurations, and per-sample
artifacts are available at
\url{https://github.com/KookiesNKareem/replaykv}.
\end{abstract}

\section{Introduction}

The cost of serving a long context is determined by the length of the
context rather than by the needs of the query. A 7B-parameter model holding
128K tokens of KV cache occupies several gigabytes per sequence; at one
million tokens the cache exceeds the memory of the largest single
accelerators, and at eight million tokens it cannot be materialized at all.
Across retrieval, tracking, aggregation, and question answering, however,
the tokens that determine a given answer are few, are identifiable cheaply
from the token stream itself, and differ from query to query. Long-context
serving therefore pays per-token costs for per-query needs.

\sysname{} changes this contract. Context is ingested once into a compact
index built on CPU from the token stream the engine already has: a lexical
channel of per-block term statistics, and a semantic channel distilled
offline, once per tokenizer, from an embedding model into a static
token-to-cluster lookup table of 2.4\,MB. At query time, a planner applies
typed replay operators (sparse evidence retrieval, ingest-time aggregation
sketches, and a multi-hop QA operator) to select a bounded working set,
typically one to two thousand tokens, which is all the model attends to.
The online path is therefore token-native and CPU-side until replay, and a
confidence gate applies the semantic channel only when lexical evidence is
weak, so precise lexical anchors are not diluted. The claim is deliberately
scoped: a serving architecture for evidence-shaped long-context workloads,
with a bounded GPU working set and no online encoder; we do not claim
general reasoning over arbitrary long contexts, and workloads requiring
diffuse attention are routed to the engine's native path
(Section~\ref{sec:serving}).

\sysname{} shares its re-prompting structure with retrieval-augmented
generation. The distinction is architectural and rests on three
properties: (i) no encoder runs online, at
ingest or query time; (ii) the index derives from the engine's own token
stream rather than an external embedding store; and (iii) the GPU working
set is bounded by construction. The differences are also empirical.
Under an identical pipeline, matched token budget, and paired samples, a
strong embedding retriever (BGE-large) matches our recall on
synthetic needle tasks but trails on LongBench-v2 (\lbEmbed{} vs.\
\lbSparse{} at n=176, 11--5 paired discordants), while requiring
per-context GPU encoding, an index roughly $100\times$ larger, and a
second resident model. The information needed to locate evidence is
already present in the token stream; a one-time distilled lookup recovers
it at negligible serving cost.

On official RULER data at 128K, \sysname{} exceeds dense full-context
attention at every model scale evaluated, by 27.4 points at 7B, 24.7 at
14B, and 15.5 at 32B, and by 19.0 on held-out Llama-3.1-8B
(Table~\ref{tab:headline}).
Dense attention degrades over very long inputs, for the YaRN-extended Qwen
models and for natively long-context Llama-3.1 alike, whereas a model
reading a short replay operates in its strongest regime. The gap holds on
a held-out model family that the method was not developed against. Quality
remains 95.0\%--100.0\% from 1M to 8M tokens on one A100 with peak memory
constant at \flatGpuGB\,GB (Figure~\ref{fig:scaling}). Multi-hop QA isolates the
division of labor: with evidence recall at 100\% under a fixed operator,
accuracy rises from 40\% to 80\% to 100\% across 7B, 14B, and 32B, indicating
that the system supplies evidence while synthesis scales with the model.

This paper makes four contributions:
\begin{enumerate}
  \item A self-built index for long-context serving: lexical statistics
  combined with an embedder distilled once per tokenizer into a static
  cluster table, with a confidence gate that raises alias retrieval from
  14.6\% to 100\% at no measured cost to lexical precision.
  \item Typed replay operators (evidence retrieval with diversification,
  aggregation sketches, and a multi-hop QA operator with question-adjacent
  bridge-entity ranking), declared per task class and fixed before
  evaluation.
  \item A serving integration as a vLLM plugin requiring no fork, and an
  engine-agnostic OpenAI-compatible proxy that serves million-token
  contexts on consumer GPUs running Ollama or llama.cpp.
  \item An evaluation protocol using official data generators, paired
  sample IDs with n$\geq$5, needle-absent controls, baselines run on
  identical data, and documented negative results
  (Section~\ref{sec:eval}).
\end{enumerate}

\section{Background and Motivation}
\label{sec:motivation}

\paragraph{The cost anatomy of long-context serving.}
A transformer serving a sequence of length $n$ pays three $n$-dependent
costs: $O(n^2)$ attention at prefill, $O(n)$ KV reads per decoded token,
and, the binding constraint in practice, $O(n)$ KV residency
per sequence for the lifetime of the request. For Qwen2.5-7B with grouped
query attention, KV residency is $\sim$57\,KB per token: 7.5\,GB per
sequence at 128K, 57\,GB at 1M, and 470\,GB at 8M, excluding model
weights.
Residency, unlike compute, cannot be amortized by batching; batching
multiplies it. Batch capacity therefore collapses exactly where
long-context serving is most valuable.

\paragraph{Existing approaches keep paying per token.}
Three families of techniques attack these costs, and each retains the
per-token contract. \emph{Eviction and compression} methods such as
StreamingLLM~\citep{xiao2024streamingllm}, H2O~\citep{zhang2023h2o},
SnapKV~\citep{li2024snapkv}, and PyramidKV~\citep{cai2024pyramidkv} keep
a fixed fraction of tokens resident, chosen at prefill time. Because the choice is made before the query is known, recall
degrades sharply with the eviction rate: on official RULER data at 128K,
SnapKV and StreamingLLM score \snapHalf{} and \streamHalf{} even when
keeping half the context, and \snapNine{}--\streamNine{} at 90\% eviction
(Section~\ref{sec:eval}), while a bounded-replay working set corresponds
to $\sim$99\% eviction. \emph{Retrieval-augmented attention} methods such as
Quest~\citep{tang2024quest}, ParisKV~\citep{qi2026pariskv}, and
ShadowKV~\citep{sun2024shadowkv} select tokens per decoding step, which preserves
quality but keeps the full KV resident on GPU, compressed, or staged from
host, so memory still scales with $n$.
\emph{External RAG} breaks the residency dependence by storing text in an
embedding index, but imports a second model into the serving path and pays
per-context GPU encoding: 3.9\,s and 32\,MB per million tokens for a strong
open-weight embedder, against 0.44\,s on CPU and 0.33\,MB for the index
described below.

\paragraph{Requirements.}
These observations fix the design space. The index must be built from the
token stream the serving engine already possesses, at CPU cost, in one
streaming pass (R1). The model's working set, and hence KV residency,
must be bounded independent of $n$ (R2). Task coverage beyond point
retrieval (aggregation, multi-hop) must come from operators declared per
task \emph{class} and fixed before any benchmark is run, not from
benchmark-specific adaptation (R3). And the system must compose with an
existing serving engine rather than replace it (R4). \sysname{} satisfies
all four.

\section{\sysname{} Design}
\label{sec:method}

\begin{figure}[t]
  \centering
  \includegraphics[width=\linewidth]{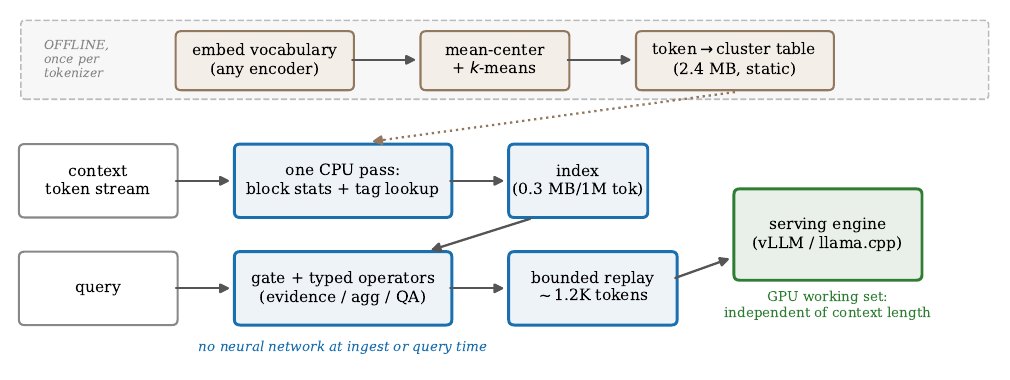}
  \caption{\sysname{} overview. Offline, once per tokenizer, an embedding
  model is distilled into a static token-to-cluster table; at serving time
  one CPU pass indexes the engine's own token stream, and typed operators
  select a bounded replay that is all the model attends to. No neural
  network, vector store, or second model exists in the serving path.}
  \label{fig:arch}
\end{figure}

\sysname{} comprises an ingest-time index, a set of query-time replay
operators, and a serving integration (Figure~\ref{fig:arch}). We describe
each in turn.

\subsection{Ingest: a self-built index}
\label{sec:index}

At ingest, the context's token IDs are partitioned into fixed blocks of 64
tokens, and each block is summarized by five lexical statistics (IDF and
TF--IDF overlap structures, exact-match and bigram tables, and recency).
The index is built in one streaming pass on CPU and no model forward pass
occurs; measured cost is 0.4--1.3\,s and 0.33\,MB per million tokens at
the 1M scale, rising to 30\,s per context at 8M in our current
implementation (Table~\ref{tab:context}).

Lexical statistics cannot bridge paraphrase: a query about an ``access
code'' will not retrieve a block that says ``credential.'' We close this
gap with a \emph{distilled semantic channel}. Offline, once per tokenizer,
every vocabulary piece is decoded to text and embedded with an
off-the-shelf encoder~\citep{xiao2023cpack}; the embeddings are
mean-centered (single-word embeddings are otherwise strongly anisotropic),
renormalized, and clustered with $k$-means into $K{=}1024$ clusters. Only
the resulting token-to-cluster table ships with the system: for each
vocabulary entry, the IDs of its $m{=}4$ nearest clusters, a
$|V|\times4$ array of 32-bit integers ($151{,}665 \times 4 \times
4$\,bytes $\approx$ 2.4\,MB). The encoder never runs again. At
ingest, each block appends the distinct nearest-cluster IDs of its tokens
as synthetic tag tokens; at query time, each query token expands to all
four stored clusters. This asymmetry buys recall on the query side while
keeping block-side storage and precision intact. The same IDF machinery
then scores tags and terms uniformly, automatically discounting clusters
that occur everywhere.

Two negative empirical results inform this construction. Clustering the LLM's
\emph{own} input-embedding matrix fails outright: that space encodes
surface form, not meaning ($\cos(\text{code},\text{credential}){=}0.03$,
with nearest neighbors being casing and language variants). Cluster
granularity also matters: $K{=}4096$ splits related concepts and loses the
paraphrase bridge, while $K\in[512,2048]$ works across both tokenizer
families we evaluate; $K$ is calibrated only on a known-evidence harness,
never on evaluation benchmarks.

Semantic expansion has a cost: on queries with strong lexical anchors it
adds distractors, the same precision loss that degrades embedding
retrieval end-to-end (Section~\ref{sec:eval}). \sysname{} therefore applies
a \emph{confidence gate}: the lexical channel runs first, and the semantic
channel is consulted only when the top lexical score falls below a
threshold $\tau{=}1.0$, chosen a priori from the bimodal score separation
on synthetic data (lexically blind queries score ${\sim}0.16$; anchored
queries ${\geq}2$). Gated this way, the semantic channel raises
alias/paraphrase recall from 14.6\% to 100\% while leaving strong-anchor
rankings bit-identical to the lexical baseline.

\subsection{Query time: typed replay operators}
\label{sec:operators}

A query is answered by a replay operator chosen by task class; operators
are declared and fixed before evaluation (requirement R3), and operator
choice is reported with every result.

\emph{Evidence retrieval}, the default operator, ranks blocks with the
gated index, applies non-maximum suppression (NMS) so that near-duplicate
blocks
do not crowd the budget, expands each selected block by a small radius, and
emits the merged intervals, typically 1--2K tokens under a hard cap,
into the prompt. A lightweight router selects between a compact and a wide
configuration from the query's shape.

\emph{Aggregation sketches} answer global-statistics questions (frequent or
common words) that no bounded set of evidence blocks can: an ingest-time
frequency sketch is rendered as a compact summary in place of replay
snippets. Raising the retrieval budget cannot solve these tasks; the sketch
solves them at fixed cost.

\emph{Multi-hop QA} composes retrieval through a bridge step: an initial
document retrieval is followed by bridge queries built from entities
extracted from the retrieved passages. Ranking bridge entities is the
critical choice. Raw frequency across documents is counterproductive:
the informative bridge entity (the hop-one answer) typically appears in
a single retrieved document, while uninformative entities (months,
nationalities) appear in many. We rank by the question-term overlap of
the entity's host sentence, penalized by document frequency. This change
takes single-hop QA from 66.7\% to 100\% with no regressions, and brings
evidence recall on multi-hop samples to 100\%; remaining multi-hop errors
are synthesis failures that vanish with model scale
(Figure~\ref{fig:scale}b).

\subsection{Serving integration}
\label{sec:serving}

\sysname{} integrates with vLLM~\citep{kwon2023vllm} as a plugin: a
registered attention backend and a pre-processing stage, with no fork;
prefix caching is disabled on the replay path because KV stores are
per-request. Because the
replay prompt is small and self-contained, the same logic also runs as an
engine-agnostic, OpenAI-compatible proxy in front of Ollama, llama.cpp, or
LM~Studio: the proxy is torch-free (the tag table is a numpy array), adds
$\sim$0.1\,s of CPU indexing per 30K-token request, and lets a consumer GPU
that cannot hold 128K of KV at any quantization answer questions over
million-token documents. Workloads that require diffuse attention
over the whole context (e.g., full-document summarization) are routed to
the engine's native path rather than forced through replay; we return to
this boundary in Section~\ref{sec:discussion}.

\subsection{Formal specification}
\label{sec:formal}

Let the context be tokens $x_{1:n}$ partitioned into blocks
$b_1,\dots,b_{N}$ of size $B{=}64$, and let $Q$ be the set of query token
IDs. With $\mathrm{tf}(t,b)$ the count of $t$ in $b$, document frequency
$\mathrm{df}(t)=|\{b: t\in b\}|$, and
$\mathrm{idf}(t)=\max(0,\log\frac{N+1}{\mathrm{df}(t)+1})$, the lexical
score of block $b$ is the fixed linear combination
\begin{equation}
\label{eq:score}
s(b) = 5\,\frac{\sum_{t\in Q\cap b}\mathrm{idf}(t)}{\sum_{t\in Q}\mathrm{idf}(t)}
\;+\; 3\,\frac{\sum_{t\in Q}\min(\mathrm{tf}(t,b),3)\,\mathrm{idf}(t)}{3\sum_{t\in Q}\mathrm{idf}(t)}
\;+\; \tfrac12\,\frac{|Q\cap b|}{|Q|}
\;+\; 2\,g(b)
\;+\; \tfrac1{20}\,\frac{i_b}{N-1},
\end{equation}
where $g(b)$ is the fraction of query bigrams present in $b$ and $i_b$ is
the block index (recency). The semantic channel augments term sets: with
$C(t)\in\{1..K\}^{4}$ the stored nearest clusters of token $t$, a block
contributes $\{C_1(t):t\in b\}$ (nearest cluster only) and the query
contributes $\bigcup_{t\in Q}C_{1:4}(t)$ as synthetic terms scored by
Equation~\ref{eq:score} unchanged. The gate applies the semantic channel
iff $\max_b s_{\mathrm{lex}}(b) < \tau$. Selection takes the top-$k$ blocks
by score subject to greedy non-maximum suppression (keep $b$ iff
$|i_b-i_{b'}|>2r$ for all kept $b'$), expands each kept block to the
interval $[(i_b{-}r)B,\,(i_b{+}r{+}1)B)$, merges overlaps, and truncates
lowest-scoring blocks first if the merged token count exceeds the budget
$M$. For multi-hop QA, candidate bridge entities $e$ extracted from
retrieved passages are ranked by
\begin{equation}
\label{eq:bridge}
s(e) = \max_{\sigma \ni e} |Q \cap \mathrm{terms}(\sigma)|
\;-\; 5\,\mathrm{df}_{\mathrm{doc}}(e)/N_{\mathrm{doc}},
\end{equation}
the question-term overlap of the entity's best host sentence $\sigma$
penalized by its document frequency.

\begin{table}[t]
\centering
\small
\begin{tabular}{llll}
\toprule
Parameter & Value & Parameter & Value \\
\midrule
Block size $B$ & 64 & Gate threshold $\tau$ & 1.0 \\
Clusters $K$ & 1024 & Query expansion $m$ & 4 \\
Compact route $(k,r)$ & (48, 1) & Wide route $(k,r)$ & (32, 4) \\
Candidate multiplier & 6 & Budget cap $M$ & 12K (hard 20K) \\
QA initial documents & 8 & QA bridge queries & 12 \\
QA documents/bridge & 2 & QA sentences/document & 2 \\
\bottomrule
\end{tabular}
\caption{All hyperparameters, frozen before benchmark evaluation. $\tau$,
$K$, and $m$ were calibrated only on the synthetic known-evidence harness.}
\label{tab:hparams}
\end{table}

\section{Evaluation}
\label{sec:eval}

\subsection{Setup}

All experiments evaluate the scoped claim of Section~1: serving quality,
memory, and cost on evidence-shaped long-context workloads.
We evaluate on Qwen2.5-7B/14B/32B-Instruct~\citep{qwen2025qwen25} and, as a
held-out family the method was never developed against,
Llama-3.1-8B-Instruct~\citep{grattafiori2024llama3}. All \sysname{}
and baseline rows at a given scale run on the same device: 7B and 14B
rows on a single A100-80GB, and the 32B rows (ours and dense) on a single
H200, which dense 32B attention requires at 128K. Benchmark data come from the official NVIDIA
RULER~\citep{hsieh2024ruler} generators at every context length (128K
through 8M), with n=5 samples per task; synthetic tasks include
needle-absent controls, and LongBench-v2~\citep{bai2024longbenchv2}
comparisons use paired sample
IDs throughout.
Baselines are dense full-context vLLM~\citep{kwon2023vllm}
(YaRN$\times$4~\citep{peng2024yarn} for Qwen, whose native window is 32K;
Llama is native 128K); SnapKV~\citep{li2024snapkv} and
StreamingLLM~\citep{xiao2024streamingllm} via KVPress~\citep{kvpress2024}
at compression ratios 0.5 and 0.9, run on \emph{our} official 128K data
because the KVPress-bundled RULER mirror caps at 16K (PyramidKV is excluded
due to a KVPress/SDPA attention-mask incompatibility at 128K); BGE-large~\citep{xiao2023cpack}
embedding retrieval executed through the identical pipeline, budgets, and
router; BM25~\citep{robertson2009bm25}; and ParisKV~\citep{qi2026pariskv}
for memory comparisons. Operator configurations
were frozen before benchmark runs (Section~\ref{sec:operators}).

\subsection{Quality and memory across context length}

\begin{figure}[t]
  \centering
  \includegraphics[width=\linewidth]{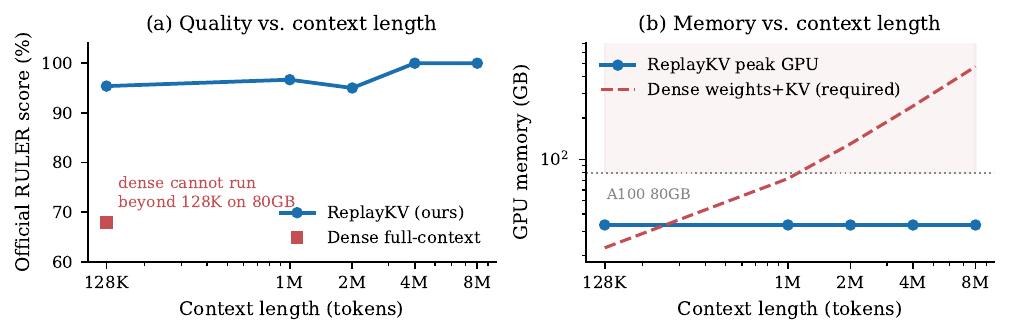}
  \caption{Official RULER quality (a) and peak GPU memory (b) versus context
  length on a single A100-80GB (Qwen2.5-7B). \sysname{} scores 95\%--100\% from
  128K to 8M tokens at a context-independent \flatGpuGB\,GB; dense attention
  scores \denseSevenB{} at 128K and cannot run beyond it on this hardware
  (at 8M it would require $\sim$470\,GB of KV alone).}
  \label{fig:scaling}
\end{figure}

\begin{table}[t]
\centering
\small
\begin{tabular}{lrrrr}
\toprule
Context & Score & Peak GPU & Active prompt & Index (CPU) \\
\midrule
128K & \rulerSevenB & 33.4\,GB & $\sim$1.5K tok & 0.08\,s \\
1M   & \rulerOneM   & 33.4\,GB & $\sim$1.2K & 1.0\,s \\
2M   & \rulerTwoM   & 33.4\,GB & $\sim$1.2K & 7.5\,s \\
4M   & \rulerFourM  & 33.4\,GB & $\sim$1.2K & 15.1\,s \\
8M   & \rulerEightM & 33.4\,GB & $\sim$1.2K & 30.3\,s \\
\bottomrule
\end{tabular}
\caption{\sysname{} on official RULER data, Qwen2.5-7B, one A100. Peak
memory is constant in context length; index cost is linear and CPU-only.}
\label{tab:context}
\end{table}

Figure~\ref{fig:scaling} and Table~\ref{tab:context} summarize behavior
across context length. From 128K to 8M tokens, a 64$\times$ range,
\sysname's RULER score stays between 95.0\% and 100.0\%, peak GPU memory is
constant to the megabyte at \flatGpuGB\,GB, the active prompt remains
$\sim$1.2K tokens, and only the CPU-side indexing cost grows with context
length, to 30\,s per 8M-token context. No dense baseline can run beyond
128K on this hardware: dense KV for a 7B model at 8M tokens is
$\sim$470\,GB before weights.

\subsection{Against dense attention across model scale}

\begin{figure}[t]
  \centering
  \includegraphics[width=\linewidth]{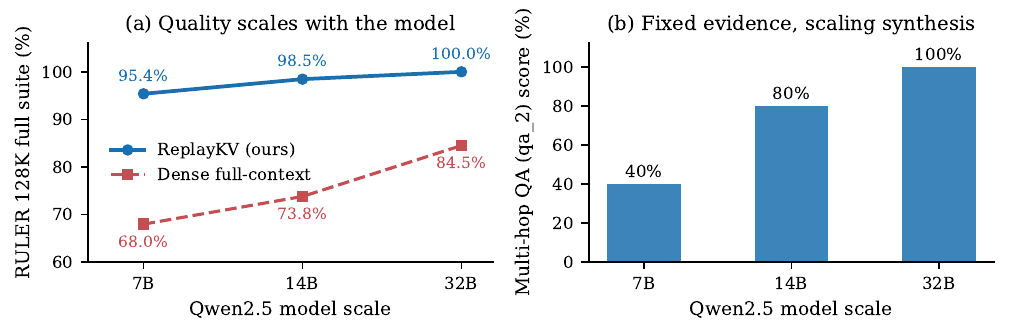}
  \caption{(a) RULER 128K full suite versus model scale: \sysname{} exceeds
  dense full-context attention at every scale, reaching \rulerThirtyTwoB{}
  at 32B. (b) Multi-hop QA (qa\_2) under an \emph{identical} operator and
  evidence: accuracy scales 40\%$\to$80\%$\to$100\% with the model.}
  \label{fig:scale}
\end{figure}

\begin{table}[t]
\centering
\small
\begin{tabular}{lcc}
\toprule
Model & Dense full-context & \sysname{} (ours) \\
\midrule
Qwen2.5-7B  & \denseSevenB    & \textbf{\rulerSevenB} \\
Qwen2.5-14B & \denseFourteenB & \textbf{\rulerFourteenB} \\
Qwen2.5-32B & \denseThirtyTwoB & \textbf{\rulerThirtyTwoB} \\
Llama-3.1-8B (held out) & \rulerLlamaDense & \textbf{\rulerLlamaOurs} \\
\bottomrule
\end{tabular}
\caption{RULER 128K full 13-task suite (n=5/task), identical official data.}
\label{tab:headline}
\end{table}

Table~\ref{tab:headline} compares against dense full-context attention on
identical data. Dense attention over 128K of context scores \denseSevenB{} (7B),
\denseFourteenB{} (14B), and \denseThirtyTwoB{} (32B) on the same data
where \sysname{} scores \rulerSevenB, \rulerFourteenB, and
\rulerThirtyTwoB: the gap narrows with scale but remains 15.5 points at
32B. The gap is not an artifact of Qwen's
YaRN context extension: Llama-3.1-8B attends to 128K natively and still
trails \sysname{} by 19 points (\rulerLlamaDense{} vs.\
\rulerLlamaOurs). Attention over hundreds of thousands of mostly
irrelevant tokens degrades, whereas a model reading a short replay
operates well within its effective context.
Figure~\ref{fig:scale}b isolates the division of labor: with the operator
and retrieved evidence held fixed and evidence recall verified at 100\%
per sample, multi-hop QA accuracy increases from 40\% to 80\% to 100\% with
model scale. The system supplies evidence; synthesis is performed by the
model and improves with scale without system changes.

\subsection{Against eviction-based compression}

\begin{figure}[t]
  \centering
  \includegraphics[width=0.8\linewidth]{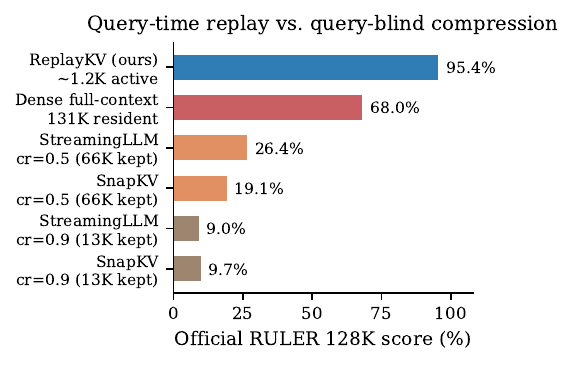}
  \caption{Official RULER 128K, identical data and scoring (Qwen2.5-7B).
  Query-blind eviction collapses even when retaining 50$\times$ more tokens
  than \sysname's active prompt.}
  \label{fig:baselines}
\end{figure}

Figure~\ref{fig:baselines} quantifies the limits of prefill-time eviction
at this operating point. Keeping half of the 128K context, SnapKV
scores \snapHalf{} and StreamingLLM \streamHalf; at 90\% eviction, which
still retains $10\times$ more tokens than our replay budget, both fall
below 10\%. The limitation is structural: eviction selects tokens before the
query is known, whereas replay selects per query. These scores are far below the methods' published short-context results,
a discrepancy that could indicate a failure of the evaluation harness
rather than of the methods. We therefore ran the identical harness, scoring, and compression
ratio at 16K context, squarely within the regime these methods were
designed for and evaluated in: SnapKV scores 76.0\% and StreamingLLM 50.0\%,
consistent with their reported behavior at moderate context, versus 19.1\%
and 26.4\% at 128K. The same pipeline that validates these methods at 16K
observes their collapse at 128K, so the degradation is attributable to
prefill-time eviction at long context rather than to the evaluation setup
(per-task detail in Appendix~\ref{app:sanity16k}).

\subsection{Against retrieval-augmented generation}

\begin{figure}[t]
  \centering
  \includegraphics[width=0.72\linewidth]{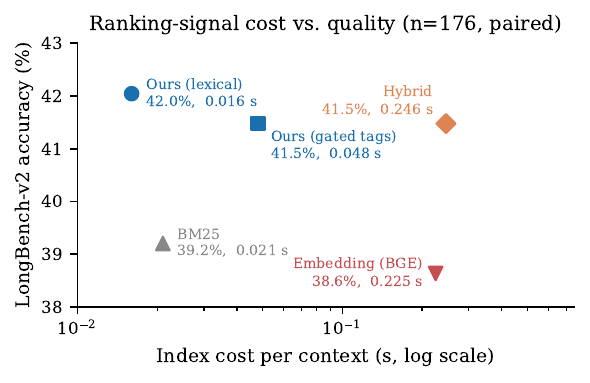}
  \caption{Index cost versus end-to-end quality for the five ranking
  signals of Table~\ref{tab:parity}. The engine-native index dominates:
  no external signal reaches its quality at any cost, and the hybrid's
  embedding pass buys no quality over the gated tags.}
  \label{fig:pareto}
\end{figure}

The nearest alternative to \sysname{} is classical RAG. We compare under
matched conditions: the same candidate generation, NMS, router, budgets,
and prompts, with only the block-ranking signal swapped. We compare BM25,
BGE-large embeddings computed per context, and a hybrid that sums
min--max-normalized BM25 and embedding scores. On synthetic
known-evidence recall the embedding retriever reaches 100\%, including on
the alias/paraphrase tasks that motivate our semantic channel, so recall
alone does not separate the approaches. On real tasks, it does
(Table~\ref{tab:parity}, Figure~\ref{fig:pareto}): every external
ranking trails the
engine-native index at near-identical prompt budgets, the hybrid's
embedding pass buys nothing over our gated tags, and full-context vLLM
reaches \lbFull{} on the n=98 slice.

\begin{table}[t]
\centering
\small
\begin{tabular}{lrrrl}
\toprule
Ranking signal & Acc. & Prompt (tok) & Index & vs.\ ours \\
\midrule
\sysname{} lexical (ours) & \textbf{\lbSparse} & 10{,}972 & 0.016\,s CPU & -- \\
\sysname{} gated tags (ours) & \lbTags & 10{,}971 & 0.048\,s CPU & 3--2 \\
Hybrid (BM25+embedding) & 41.48\% & 10{,}954 & GPU encoder$^{*}$ & 4--3 \\
BM25 & 39.20\% & 10{,}976 & 0.021\,s CPU & 12--7 \\
Embedding (BGE-large) & \lbEmbed & 10{,}970 & 0.225\,s GPU$^{*}$ & 11--5 \\
\bottomrule
\end{tabular}
\caption{LongBench-v2 (short, n=176, paired sample IDs) with only the
block-ranking signal varied; all other pipeline components and budgets
identical. ``vs.\ ours'' counts paired discordants against the lexical
row. $^{*}$Embedding-based rankings additionally require 4.2\,MB of
per-context vectors and a resident 335M-parameter encoder; per-record
timings for the hybrid understate this cost due to embedding caching.}
\label{tab:parity}
\end{table}

On the
held-out Llama family, which performs near chance on this benchmark, all
methods are statistically indistinguishable (discordants 10--6 and 11--7,
$p\approx0.45$). The cost asymmetry remains: per million-token context,
the embedding index costs 3.9\,s of GPU encoding and 32\,MB against
0.44\,s of CPU and 0.33\,MB, and it keeps a 335M-parameter encoder
resident in the serving path.

\subsection{Ablations}

\paragraph{Distilled tags.} The distilled semantic channel matches a
hand-specified concept vocabulary on the full known-evidence harness
(alias recall 14.6\%$\to$100\%; lexical tasks unchanged; distractor counts
flat), so no hand-engineered vocabulary is required. Disabling query-side soft
expansion (top-1 instead of top-4 clusters) collapses alias recall back to
14.6\%, identifying the mechanism. Clustering the LLM's own input
embeddings fails entirely, and $K{=}4096$ overshoots granularity
(Section~\ref{sec:index}).

\paragraph{Confidence gate.} Always-on semantic expansion costs 2--3
LongBench-v2 points, mirroring the embedding retriever's
precision loss, while the gated configuration leaves strong-anchor
rankings bit-identical to lexical on 63 of 63 gated-off samples and is
statistically indistinguishable from the lexical baseline overall
(discordants 3--2 at n=176, and 2--2 on Llama).

\paragraph{Bridge ranking.} Replacing frequency-ranked bridge entities with
question-adjacency-plus-rarity ranking moves single-hop QA from 66.7\% to
100\% and determines whether the multi-hop bridge entity enters the query
set at all.

\subsection{Serving costs}

Because each sequence's working set is a $\sim$1.2K-token replay,
decode throughput is invariant in context length and scales with batch
size (Table~\ref{tab:serving}): decode throughput at 1M tokens equals
that at 128K to within 0.4\%, and batch~16 delivers 14.1$\times$ the
single-stream rate with all retrievals correct. Time to first token does
grow with context length through the CPU indexing pass, from 0.06\,s at
128K to 5.05\,s at 1M for a batch of 16 (Table~\ref{tab:serving},
right); we report both rather than folding them into one number. On the same GPU class,
model, and context, ParisKV~\citep{qi2026pariskv} (which keeps compressed
KV resident and retrieves per step) measures 39.7\,tok/s at batch~1 and
exhausts an 80\,GB device by batch~8: \sysname{} serves 2.4$\times$ its
single-stream throughput and $\sim$34$\times$ its aggregate at batch~16,
an operating point unreachable for per-token-resident designs; ParisKV's
batch-1 memory (24.5\,GB) is lower than our configured 33.4\,GB peak,
but grows per sequence while ours is constant in both batch and context.
The throughput contrast reflects the architecture rather than kernel
quality: per-step retrieval decodes against the full-context KV, while
replay decodes against $\sim$1.2K tokens. End-to-end, the LongBench-v2
n=98 slice completes in 81.5\,s versus 339.2\,s for full-context vLLM
(4.2$\times$), and the 65-prompt RULER 128K suite that required
8.5\,hours with dense 32B attention on an H200 completes with \sysname{}
in minutes on the same H200; the 4.2$\times$ LongBench-v2 comparison is
likewise within-device (both on one A100). All timing comparisons in this
paper are between runs on identical hardware.

\begin{table}[t]
\centering
\small
\begin{tabular}{lrrrrrr}
\toprule
& \multicolumn{3}{c}{Decode tok/s} & \multicolumn{3}{c}{Index s/request} \\
\cmidrule(lr){2-4}\cmidrule(lr){5-7}
Context & B=1 & B=4 & B=16 & B=1 & B=4 & B=16 \\
\midrule
128K & 94.5 & 371 & 1{,}333 & 0.06 & 0.18 & 0.65 \\
1M   & 94.8 & 372 & 1{,}330 & 0.33 & 1.20 & 5.05 \\
\bottomrule
\end{tabular}
\caption{Batched serving on one A100 (Qwen2.5-7B, needle retrieval, all
correct). Decode throughput is independent of context length and scales
with batch; only CPU-side indexing grows with context.}
\label{tab:serving}
\end{table}

\section{Related Work}
\label{sec:related}

\paragraph{KV-cache eviction and compression.}
StreamingLLM~\citep{xiao2024streamingllm}, H2O~\citep{zhang2023h2o},
SnapKV~\citep{li2024snapkv}, and PyramidKV~\citep{cai2024pyramidkv} reduce
residency by keeping a
subset of tokens chosen from attention statistics at prefill time, and the
KVPress library~\citep{kvpress2024} standardizes their evaluation. These
methods are effective at moderate compression and short-to-medium
contexts, but the choice of what to keep is made before the query exists;
at the eviction rates required by a context-independent working set, recall collapses
(Figure~\ref{fig:baselines}). \sysname{} differs in when selection
happens, per query rather than per prefill, and in keeping the full context
available on the index side at negligible cost.

\paragraph{Retrieval-augmented attention.}
Quest~\citep{tang2024quest} selects KV pages per decoding step from
page-level metadata; ParisKV~\citep{qi2026pariskv} and
ShadowKV~\citep{sun2024shadowkv} keep compressed or offloaded
representations and retrieve
exact entries on demand. These systems preserve dense-attention quality but
retain $O(n)$ state per sequence on or near the GPU, so memory and batch
capacity scale with context length. In preliminary experiments we
explored this line with a learned block scorer whose advantage over
Quest's heuristic grew with model scale; those findings inform the
selector design here but are otherwise orthogonal to the present system's
contribution.

\paragraph{Retrieval-augmented generation.}
Classical RAG pipelines index text with an embedding model and re-prompt
with retrieved passages. \sysname{} shares the re-prompting structure but
differs in the index: built from the engine's own token stream on CPU, with
semantics distilled offline into a static table rather than computed per
context by a resident encoder. Section~\ref{sec:eval} provides what we
believe is the first same-pipeline, matched-budget isolation of the ranking
signal itself, separating index quality from pipeline effects.

\paragraph{Long-context architectures and memory systems.}
Linear-attention and state-space models~\citep{gu2023mamba} change the
architecture to escape quadratic attention, and agent-memory systems
(e.g., MemGPT~\citep{packer2023memgpt}) manage context at the orchestration
layer; both are complementary to a serving-layer index over an unmodified
transformer.
Hierarchical KV-movement systems such as Strata~\citep{xie2025strata}
optimize where KV is placed; \sysname{} reduces how much KV must exist.
RULER~\citep{hsieh2024ruler} and
LongBench-v2~\citep{bai2024longbenchv2} provide the evaluation substrate,
and our results reinforce a
finding of the former: dense attention's effective context lags its
claimed window, which is precisely the regime where bounded replay wins.

\section{Discussion and Limitations}
\label{sec:discussion}

\paragraph{Where bounded replay is the wrong tool.}
Tasks whose answer is a function of most of the context, such as
full-document summarization or global style analysis, cannot be served
from a bounded working set, however well selected. This boundary is why
the paper's claim is scoped to evidence-shaped workloads. \sysname{}
treats it as a routing decision:
such requests fall through to the engine's native dense path rather than
failing silently inside replay. The typed-operator interface
makes the boundary explicit, but characterizing it more finely, and
quantifying replay quality on diffuse tasks, remains open.

\paragraph{Synthesis is bounded by the model.}
With evidence recall at 100\%, multi-hop QA accuracy is set entirely by the
serving model's ability to reason over the replayed evidence (40\%/80\%/100\% at
7B/14B/32B). The system cannot repair comparison errors or
answer-granularity mismatches, and small models remain sensitive to
distractor blocks in the replay; the proxy mitigates this with a
relative-score cutoff, but the sensitivity remains.

\paragraph{Calibration surface.}
The semantic channel exposes two knobs: cluster count $K$ and query-side
expansion $m$. Both are calibrated exclusively on a synthetic
known-evidence harness, and the working range is wide ($K\in[512,2048]$
across two tokenizer families), but it is not unbounded: $K{=}4096$
split a concept pair on the Llama vocabulary while 512 and 2048
did not. A per-tokenizer calibration step is part of the method's honest
cost.

\paragraph{Benchmark shape.}
RULER and LongBench-v2 are evidence-shaped, and synthetic recall favors
semantic-outlier detection; our embedding baseline is perfect on
synthetics yet trails end-to-end, which is why we report both. Benchmarks
that genuinely require diffuse long-range integration are scarce, and our
claims should be read within that boundary. On models near chance for a
benchmark (Llama-8B on LongBench-v2), selector comparisons lose statistical
power, and we report them as indistinguishable rather than as wins.

\paragraph{Serving maturity.}
The replay path batches naturally and the proxy serves any
OpenAI-compatible engine, but the compressed-KV decode backend used for
diffuse-attention fallback is validated at small batch sizes only, and
prefix caching is disabled on the replay path. Production-grade admission
control and cross-request index reuse are outside the scope of the
current work.

\section{Conclusion}

We presented \sysname, a long-context serving system in which context is
ingested once into a CPU-built index and each query is answered from a
bounded replay, making KV residency independent of context length. The
index's semantic component is distilled offline into a static
token-to-cluster table, replay operators are typed and fixed before
evaluation, and the system integrates with vLLM as a plugin and with local
inference engines through an OpenAI-compatible proxy. On official RULER
data, \sysname{} exceeds dense full-context attention at every model scale
evaluated and on a held-out model family, sustains 95.0\%--100.0\% from 1M to 8M
tokens on a single A100 at constant memory, and outperforms eviction
baselines that retain $50\times$ its token budget as well as a
matched-budget embedding-retrieval pipeline that requires roughly
$100\times$ its index memory. Because the model reads only a short replay,
quality improves with model scale without system changes. All comparisons
are paired on identical official data; code, exact runners, frozen
configurations, and per-sample artifacts are available at
\url{https://github.com/KookiesNKareem/replaykv}.

\bibliography{refs}
\bibliographystyle{tmlr}

\appendix
\section{Per-task results and statistical detail}
\label{app:pertask}

Table~\ref{tab:pertask} reports per-task scores for the RULER 128K full
suite (n=5 samples per task, 65 per run; official NVIDIA generator,
validation subset, base template). Bracketed intervals are 95\% bootstrap
confidence intervals over the 65 per-sample scores (10{,}000 resamples).
Sample inputs are bit-identical across methods within each model family.

\begin{table}[h]
\centering\scriptsize\setlength{\tabcolsep}{2.5pt}
\begin{tabular}{lrrrrrrrrrrrrrrl}
\toprule
Run & S1 & S2 & S3 & MK1 & MK2 & MK3 & MV & MQ & VT & CWE & FWE & QA1 & QA2 & Mean & 95\% CI \\
\midrule
Ours 7B & 100\% & 100\% & 100\% & 100\% & 100\% & 100\% & 100\% & 100\% & 100\% & 100\% & 100\% & 100\% & 40\% & 95.4\% & [89.2\%, 100.0\%] \\
Ours 14B & 100\% & 100\% & 100\% & 100\% & 100\% & 100\% & 100\% & 100\% & 100\% & 100\% & 100\% & 100\% & 80\% & 98.5\% & [95.4\%, 100.0\%] \\
Ours 32B & 100\% & 100\% & 100\% & 100\% & 100\% & 100\% & 100\% & 100\% & 100\% & 100\% & 100\% & 100\% & 100\% & 100.0\% & [100.0\%, 100.0\%] \\
Dense 7B & 100\% & 100\% & 100\% & 100\% & 20\% & 20\% & 60\% & 100\% & 96\% & 34\% & 53\% & 80\% & 20\% & 68.0\% & [57.9\%, 77.5\%] \\
Dense 14B & 100\% & 100\% & 100\% & 100\% & 60\% & 0\% & 85\% & 100\% & 96\% & 58\% & 100\% & 40\% & 20\% & 73.8\% & [63.5\%, 83.2\%] \\
Dense 32B & 100\% & 100\% & 100\% & 100\% & 80\% & 60\% & 95\% & 100\% & 100\% & 70\% & 93\% & 60\% & 40\% & 84.5\% & [76.0\%, 91.9\%] \\
Ours Llama-8B & 100\% & 100\% & 100\% & 100\% & 100\% & 100\% & 100\% & 100\% & 100\% & 100\% & 100\% & 60\% & 80\% & 95.4\% & [89.2\%, 100.0\%] \\
Dense Llama-8B & 100\% & 100\% & 100\% & 100\% & 80\% & 60\% & 100\% & 100\% & 64\% & 2\% & 67\% & 80\% & 40\% & 76.4\% & [66.3\%, 85.6\%] \\
\bottomrule
\end{tabular}
\caption{Per-task RULER 128K scores. S/MK/MV/MQ = NIAH single/multikey/
multivalue/multiquery; VT = variable tracking; CWE/FWE = common/frequent
words extraction.}
\label{tab:pertask}
\end{table}

Beyond 1M tokens (Table~\ref{tab:context}), runs use n=5 samples per task
over four scalable tasks at 2M/4M/8M (single needle, multikey needle,
variable tracking, frequent words) and n=5 over six tasks at 1M. All
artifacts (per-sample JSONL records, summary files, and exact commands)
are included in the released repository.

\section{Eviction-baseline harness verification at 16K}
\label{app:sanity16k}

Because SnapKV and StreamingLLM score far below their published
short-context results at 128K (Figure~\ref{fig:baselines}), we verify
harness fidelity by running the identical pipeline at 16K context
(official RULER data, n=5/task, compression 0.5), within the regime these
methods were designed for. SnapKV scores 76.0\% (niah\_single 100\%, vt 84\%,
qa\_1 60\%, niah\_multikey 60\%) and StreamingLLM 50.0\%, consistent with their
published behavior at moderate context, versus 19.1\% and 26.4\% at 128K under
the same harness, scoring, and compression ratio. The collapse at 128K is
therefore a property of prefill-time eviction at long context, not of the
evaluation setup. StreamingLLM's lower 16K score reflects its design:
without query awareness, needles outside the attention-sink and recency
windows are unrecoverable.

\end{document}